\documentclass[12pt,preprint]{elsarticle}
\usepackage[margin=1in]{geometry}
\usepackage{graphicx}
\usepackage{booktabs}
\usepackage{amsmath}
\usepackage{silence}
\usepackage{microtype}

\usepackage{xcolor}

\usepackage[colorlinks=true, urlcolor=blue, citecolor=black, linkcolor=black]{hyperref}

\begin{document}

\begin{frontmatter}

\title{Phase Diagram Construction Using Universal Machine Learning Interatomic Potentials}

\author[1]{Kareem Abdelmaqsoud}
\author[2]{Karim Gadelrab\corref{cor1}}
\ead{karim.gadelrab@us.bosch.com}

\cortext[cor1]{Corresponding author}

\address[1]{Department of Chemical Engineering, Carnegie Mellon University, 5000 Forbes Ave, Pittsburgh, PA 15213, United States}
\address[2]{Research and Technology Center, Robert Bosch LLC, Watertown, Massachusetts 02472, United States}

\begin{abstract}
Constructing atomistic phase diagrams traditionally requires running extensive density functional theory (DFT) calculations to train custom interatomic potentials for a given material of interest, which is a time-consuming and computationally intensive bottleneck. Universal machine learning interatomic potentials (uMLIPs) enable phase diagram construction across a broad range of materials without the need to acquire DFT data. Here, we evaluate four uMLIPs by computing the Al--Ge and Al--Si binary phase diagrams alongside the Al--Ge--Si ternary eutectic valley using thermodynamic integration. All four potentials reproduce the overall features of both phase diagrams. PBE-trained potentials underestimate the melting points of Al, Ge and Si and the binary eutectic temperatures. Direct DFT calculations on configurations from the simulations show that most of the Ge and Si error comes from PBE itself, with a smaller but non-negligible contribution from the potentials. Switching the training functional to r$^{2}$SCAN substantially reduces the errors for Ge and Si and brings the binary eutectic temperatures close to experiment, partly through cancellation of errors. Furthermore, uMLIPs qualitatively capture the trend describing the effect of increasing the Si concentration on the ternary eutectic valley. Because of the combined errors of the reference functional, the training-set coverage and the fit quality of the potential, the accuracy of a uMLIP-computed phase diagram cannot be inferred from static benchmarks such as energy and force errors. Phase diagrams therefore provide a demanding, engineering-relevant thermodynamic benchmark that is useful for the development of uMLIPs.
\end{abstract}

\end{frontmatter}

\vspace*{\fill}
\footnotesize
\noindent \copyright{} 2026. This manuscript version is made available under the CC-BY-NC-ND 4.0 license \url{https://creativecommons.org/licenses/by-nc-nd/4.0/}\\
Accepted in \textit{Computational Materials Science}, Vol.~278 (2027), 115348. DOI: \url{https://doi.org/10.1016/j.commatsci.2026.115348}
\normalsize

\newpage

\section{Introduction}

\subsection{Background and Motivation}
Calculating phase diagrams using atomistic simulations traditionally requires constructing and validating a custom interatomic potential for each system of interest. This is a computationally intensive process requiring thousands of density functional theory (DFT) calculations \cite{menon_electrons_2024}. Universal machine learning interatomic potentials (uMLIPs), trained on vast DFT datasets spanning much of the periodic table \cite{batatia_foundation_2025,barros-luque_open_2026,kaplan_foundational_2025,wood_uma_2025}, provide a way around this bottleneck. Because uMLIPs can be deployed across arbitrary elemental combinations without re-parameterization, they enable a chemistry-agnostic workflow where phase stability across diverse alloy systems can be evaluated directly through atomistic simulations.

The domain of validity for a system-specific potential is determined by its fitting data. For a universal potential, however, accuracy varies across systems according to how closely the target chemistry, phases, and thermodynamic conditions mirror its training set. Accuracy further depends on the level of theory of the reference labels and on the capacity of the model architecture to learn from those data. Consequently, the accuracy of a universal potential must be established for the chemical system of interest, not aggregated across multiple systems.

Universal potentials are currently evaluated and ranked on energy and force errors from single-point DFT calculations on held-out configurations, as well as 0~K thermodynamic stability against DFT convex hulls \cite{riebesell_framework_2025}. Both are static, near-equilibrium metrics referenced to the training functional, and several studies have established that they poorly predict performance in dynamical simulations. Specifically, high accuracy on single-point evaluations does not guarantee reliable molecular dynamics simulation \cite{fu_forces_2023,stocker_how_2022}. Standard numerical metrics therefore need to be complemented by physically motivated benchmarks \cite{morrow_how_2023,chiang_mlip_2026}. Phase diagrams represent a challenging benchmark for uMLIPs, where reliable phase boundaries require free energies converged to within 1--2~meV/atom \cite{swinburne_score_2025}. Free energy errors of 10--20~meV/atom can shift a computed melting point by more than 200\,$^{\circ}$C \cite{wei_incorporating_2026}. 

This work proposes the computed phase diagram as a physically motivated benchmark for three reasons. First, free energy integrates the potential energy surface over the configuration space accessible at a given temperature, directly probing thermally sampled states rather than the immediate neighborhood of relaxed structures. Second, phase boundaries are sensitive to small thermodynamic errors between competing phases. Third, the invariant features of a phase diagram, such as elemental melting points and eutectic compositions and temperatures, are established experimentally and hold direct engineering relevance.

\subsection{Related Work}

Constructing a phase diagram requires determining the Gibbs free energy $G(T)$ for every competing phase. The \textsc{calphy} package provides an automated implementation of this calculation through thermodynamic integration in molecular dynamics within the pyiron workflow environment \cite{menon_automated_2021,menon_electrons_2024}. However, previous \textsc{calphy} demonstrations were restricted to classical interatomic potentials, such as embedded atom method potentials, or system-specific machine learning architectures, including neural network potentials and atomic cluster expansions parameterized for single alloys. Machine learning potentials have since been used to compute elemental melting points \cite{wisesa_assessing_2026}. The present work integrates uMLIPs into this automated framework and extends it to the binary and ternary phase diagrams of alloys.

Phase diagrams have recently been computed from uMLIPs for refractory alloys within the PhaseForge framework \cite{zhu_machine_2025}, in which free energies are represented by a CALPHAD model fitted to static energies of relaxed special quasirandom structures together with a harmonic estimate of vibrational entropy. Two considerations motivate the approach adopted here. First, thermodynamic integration in molecular dynamics captures anharmonicity to all orders within the potential and treats liquid and solid phases in the same way, which is essential for eutectic equilibria. Second, CALPHAD models assign each phase a continuous Gibbs energy across the entire composition range, requiring free energy values for mechanically unstable element lattices such as FCC Cr. Handling these unstable states relies on inflection detection procedures \cite{van_de_walle_free_2015} requiring extra DFT calculations, with existing reference data restricted to BCC, FCC, and HCP metallic lattices. Alloys containing diamond structure elements, such as Ge and Si, therefore fall outside the scope of that approach unless those DFT calculations are performed. Thermodynamic integration requires no artificial constructs of this kind, because each phase is simulated only under conditions where it physically exists.

\subsection{Research Objectives and Contributions}

The primary system chosen for this evaluation is Al--Ge, driven by its technological importance in the packaging of microelectromechanical systems (MEMS). MEMS are widely used as sensors in electronics, automotive, and aerospace applications, where hermetic sealing protects their components from environmental degradation. Eutectic bonding in Al--Ge provides a low-temperature and complementary metal oxide semiconductor (CMOS) compatible sealing solution, operating at 424\,$^{\circ}$C \cite{perez-quintana_aluminum-germanium_2005,dimez_temperature-dependent_2025}. In practice, the bonding material is not strictly binary. Aluminum metallization in CMOS commonly contains Si, and a Si--Ge--Al layer has been identified in bonds formed with polysilicon metallization \cite{park_microstructure_2011}. Joint melting behavior is therefore governed by the Al--Ge--Si ternary system. The evaluation accordingly covers the Al--Ge and Al--Si binaries together with the Al--Ge--Si ternary.

The authors are not aware of a classical interatomic potential suitable for studying the Al--Ge binary or the Al--Ge--Si ternary system. The NIST Interatomic Potentials Repository contains no entry for Al--Ge or Al--Ge--Si \cite{becker_considerations_2013,lucas_hale_nist_2016}, meaning their phase diagrams cannot be constructed atomistically without first collecting DFT data and training a custom potential. The closest available model is an angular-dependent potential for the Si--Au--Al system, optimized for structure and phase transitions in Si--Au and Si--Al alloys with particular attention to liquid and amorphous states \cite{starikov_optimized_2020}; however, it does not include Ge. uMLIPs can fill this gap, because they apply directly to these complex systems without prior parameterization.

Four uMLIPs are evaluated in this work. Three are trained on PBE reference data and differ in both architecture and training set: MACE-MPA-0-medium \cite{batatia_mace_2022,batatia_foundation_2025}, NequIP-OAM-M \cite{batzner_e3-equivariant_2022,barros-luque_open_2026}, and TensorNet-MatPES-PBE \cite{simeon_tensornet_2023,kaplan_foundational_2025}. The fourth, TensorNet-MatPES-r$^{2}$SCAN, shares its architecture with TensorNet-MatPES-PBE and is trained on the r$^{2}$SCAN version of MatPES, which was computed on the same pool of sampled structures. Comparing the three PBE-trained potentials therefore measures the combined effect of architecture and training data at a fixed functional, whereas comparing the two TensorNet potentials isolates the reference functional to within the difference in coverage between the two MatPES datasets.

All four potentials reproduce the qualitative shape of both binary diagrams without any system-specific fitting, but their quantitative accuracy differs markedly between the metallic and covalent ends of each diagram. The reference functional, rather than the architecture or training set, emerges as a major source of these differences, and improving the description of the covalent elements comes at a cost for the metallic one. Single-point DFT calculations on configurations from the simulations, together with a free-energy perturbation to DFT, separate the error of the functional from that of each potential. Finally, the potentials transfer to the Al--Ge--Si ternary and qualitatively reproduce the direction in which Si shifts the Al--Ge eutectic.

\section{Methods}

\subsection{Free energies}

All free energies were computed with the \textsc{calphy} \cite{menon_automated_2021} package in its temperature-sweep
mode, which combines nonequilibrium thermodynamic integration at one temperature with reversible
scaling, so that a single calculation returns the Gibbs free energy over an interval of temperature.
Solids were integrated to an Einstein crystal \cite{frenkel_new_1984} and liquids to the Uhlenbeck-Ford
model \cite{paula_leite_uhlenbeck-ford_2016}. The nonequilibrium switching and reversible-scaling algorithms are
those implemented for LAMMPS in refs.
\cite{freitas_nonequilibrium_2016,paula_leite_nonequilibrium_2019,de_koning_optimized_1999}. The molecular
dynamics used a 2\,fs timestep, 10\,000 equilibration steps and 25\,000 switching steps in the
isothermal-isobaric ensemble at zero pressure. Each calculation performed one switching cycle, and the dissipated work was estimated from the forward and backward legs of that cycle. This protocol was tested for convergence by increasing the equilibration to 25\,000 steps and the switching to 100\,000 steps, and by repeating each calculation two or three times with different random seeds. All variants agree with the original Gibbs energies to within 0.2\,meV/atom, which corresponds to about 2\,$^{\circ}$C or less in the melting points (Section~S6 of the Supplementary Information).

\textsc{calphy} was run in script mode, in which it writes the LAMMPS input decks
\cite{thompson_lammps_2022} and performs the post-processing but does not itself drive the molecular
dynamics. An orchestration layer written for this work orders the calculation, executing each deck
as a subprocess of a compiled LAMMPS binary and interleaving it with the \textsc{calphy} step that
consumes its output: equilibration and averaging, then the nonequilibrium switching, then the
forward and backward reversible-scaling legs. A stage is accepted only once its expected output files
are present, and independent compositions run concurrently in separate processes. This keeps MPI out
of the Python layer and allows each potential to be launched in the manner its pair style requires.

\subsection{Calculation workflow}

Four checkpoints were evaluated, listed in Table~\ref{tab:potentials}. Three share the PBE functional
and differ in architecture, and the fourth differs from the third only in the exchange-correlation
functional of its training labels. The LAMMPS pair style differs between them, and the \texttt{newton} setting was on for MACE and TensorNet and off for NequIP, as \texttt{pair\_nequip} requires. The workflow requires each potential to be available as a LAMMPS pair style, because the thermodynamic integration of the liquid and the reversible-scaling sweeps scale the interatomic potential through \texttt{pair\_style hybrid/scaled}. The four potentials evaluated here meet this requirement, whereas the UMA uMLIP \cite{wood_uma_2025} is currently coupled to LAMMPS only through \texttt{fix external} and cannot be used without further development.
The same protocol, structure cells, and temperature grid were used throughout, so that differences
between the resulting diagrams are attributable to the potentials alone.

\begin{table}[htbp]
\centering
\caption{The four uMLIPs, their training data, and their LAMMPS pair\_style.}
\label{tab:potentials}
\resizebox{\linewidth}{!}{%
\begin{tabular}{lllll}
\toprule
Checkpoint & Architecture & Training data & Functional & Pair style \\
\midrule
MACE-MPA-0-medium & MACE & MPtrj, sAlex & PBE & \texttt{symmetrix/mace} \\
NequIP-OAM-M & NequIP & OMat24, MPtrj, sAlex & PBE & \texttt{nequip} \\
TensorNet-PES-MatPES-PBE-2025.2 & TensorNet & MatPES & PBE & \texttt{gnnp} \\
TensorNet-PES-MatPES-r2SCAN-2025.2 & TensorNet & MatPES & r$^{2}$SCAN & \texttt{gnnp} \\
\bottomrule
\end{tabular}%
}
\end{table}

Structure cells were generated with ASE \cite{hjorth_larsen_atomic_2017} from a fixed random seed: 4000-atom FCC
cells (10$\times$10$\times$10 cubic), 4096-atom diamond cells (8$\times$8$\times$8 cubic) and
1024-atom (Ge,Si) diamond special quasirandom structures for the ternary alloys, generated with \textsc{icet} \cite{angqvist_icet_2019}; their construction and seed convergence are described in Section~S3 of the Supplementary Information. The ternary workflows for all four potentials share
one set of structure files, because the quasirandom cells come from a stochastic optimizer and
regenerating them per potential would introduce a difference unrelated to the potential.

Each binary phase diagram rests on 23 independent calculations, namely the two pure end-member solids
and 21 liquid compositions spaced by 0.05 in mole fraction. The terminal solids were treated as pure and no intermediate solid compositions were computed, since neither system forms an intermediate phase and the solid solubilities are small: at most 2.0 at\% Ge and 1.5 at\% Si in FCC Al, about 1 at\% Al in diamond Ge, and negligible Al in diamond Si \cite{mcalister_-ge_1984, murray_-si_1984}. Liquid cells were initialized from an FCC
lattice for $x \le 0.50$ and from a diamond lattice above it. The initial lattice sets only the starting density, which was confirmed by the agreement of the Gibbs free energy of the $x = 0.50$ liquid initialized from both FCC and diamond. Each ternary diagram adds 34 calculations: 15 quasirandom (Ge,Si) diamond solids (five silicon fractions, three random seeds each), pure Ge and Si diamond references of the same cell size, three liquids on the Ge--Si edge and 14 interior ternary liquids. All other inputs, namely the Al--Ge and Al--Si liquid edges, FCC-Al, and the pure-element solids and liquids, are taken unchanged from the two binary workflows of the same potential.

Throughput was benchmarked separately from the free-energy work, on a common 4000-atom FCC
aluminum cell in the NVE ensemble over 1000 timed steps at the same 2\,fs timestep, so that all three run the same protocol on the same system. MACE was run on 64 CPU cores (64 MPI ranks) through the \textsc{symmetrix} pair style \cite{wcwitt_wcwittsymmetrix_2026}; TensorNet and NequIP were run on a single NVIDIA H100 GPU. Rates are reported as ns/day and exclude setup and I/O. Because the CPU and GPU runs use different hardware, these rates indicate practical throughput rather than a like-for-like comparison of the architectures.

\subsection{Temperature windows}

With the internal phase guards inactive in the script mode of the \textsc{calphy} package, every sweep must preserve its phase across the whole window. Solids were therefore swept from well inside their stable range to 50\,$^{\circ}$C below the onset of melting, that onset having been located beforehand on deliberately overheated trial sweeps with the transition detector of \textsc{calphy}. A periodic crystal without free surfaces can be heated above its melting point before it melts, because melting must first nucleate. The Ge and Si solids remained crystalline beyond their computed melting points, so their sweeps extend past them. For FCC Al, the solid--liquid crossing lies between 20\,$^{\circ}$C below and 160\,$^{\circ}$C above the stop and is reached by extrapolation of $G(T)$.

A liquid cell must be equilibrated above its melting point or it crystallizes during equilibration. Each pure-element liquid was therefore swept over a 400 to 600\,$^{\circ}$C window starting above its melting point, and intermediate compositions took their windows by linear interpolation between the pure elements. A straight line between two molten anchors lies above the downward-dipping liquidus everywhere between them, so no interpolated composition is at risk of freezing. The liquids are thus sampled between about 930 and 2230\,$^{\circ}$C, well above the computed eutectics, so their free energies are extrapolated below the sampled window when the phase boundaries are constructed. Outside its sampled window, each $G(T)$ is continued with the constant-heat-capacity form $G(T) = a + bT + cT\ln T$, the leading terms of the standard CALPHAD expression for the Gibbs energy of pure elements \cite{dinsdale_sgte_1991,lukas_computational_2007}, fitted to the whole sweep and joined continuously at the window edge. This form follows from assuming that the heat capacity, $C_p = -T\,\partial^{2}G/\partial T^{2} = -c$, stays constant below the window, so the curvature of $G(T)$ is carried into the extrapolated range. The fitted heat capacities are 2.7 to 3.9\,$k_{\mathrm{B}}$ per atom across all phases and potentials, and the fit reproduces the sampled $G(T)$ to within 0.2\,meV/atom. The extrapolation was checked against direct calculations below the production windows, for the pure Ge and Si liquids and for Al--Ge and Al--Si liquids near the eutectic compositions measured 450 to 600\,$^{\circ}$C lower; it agrees with them to within 3.5\,meV/atom (Section~S5 of the Supplementary Information). The dependence on the liquid anchor is reported in Table~S3, and every temperature window is listed in Table~S4.

\subsection{Solution models and phase-boundary construction}

A phase diagram requires the free energy as a continuous function of composition as well as
temperature, whereas each calculation returns it at one composition. The liquid was therefore
represented by a Redlich-Kister expansion \cite{redlich_algebraic_1948},

\begin{equation}
\begin{aligned}
G_{\mathrm{liq}}(x,T) = \, & (1-x)\,G_{A}(T) + x\,G_{B}(T) \\
& + k_{\mathrm{B}}T\left[x\ln x + (1-x)\ln(1-x)\right] \\
& + x(1-x)\sum_{n} L_{n}(T)\,(1-2x)^{n},
\end{aligned}
\label{eq:rk}
\end{equation}

with $L_{n}(T) = A_{n} + B_{n}T$ and terms to $n = 2$. The end-member free energies $G_{A}$ and
$G_{B}$ are the computed pure-liquid sweeps, so only the excess term is fitted. Rearranging
Eq.~(\ref{eq:rk}) to isolate the excess makes it linear in the coefficients $A_{n}$ and $B_{n}$, which
were obtained from a single least-squares solution over every composition and every sampled
temperature simultaneously. Fitting globally rather than temperature by temperature keeps the quality
of the fit uniform across the sampled window, where the residual is of order 0.2\,meV/atom for the
Al--Ge liquid.

Melting points follow from the roots of $G_{\mathrm{liq}}(0,T) = G_{\mathrm{FCC}}(T)$ and
$G_{\mathrm{liq}}(1,T) = G_{\mathrm{diamond}}(T)$. Each liquidus branch was traced by the
common-tangent construction between the liquid and the pure terminal solid, FCC-Al or diamond Ge or Si, solved for the liquidus composition at each temperature. The eutectic is the point at which the two branches meet.

For the ternary liquid, free energies were constructed from the three binary edges using the Muggianu interpolation scheme \cite{muggianu_enthalpies_1975}, supplemented by a ternary interaction parameter, $(A + BT)\,x_{\mathrm{Al}}x_{\mathrm{Ge}}x_{\mathrm{Si}}$, fitted to 14 interior compositions. Because these compositions bracket the eutectic valley in Ge content, this parameter is interpolated along the evaluation path rather than extrapolated. The (Ge,Si) diamond phase was modeled as a non-ideal continuous solid solution. Its free energy combines ideal configurational entropy with a first-order excess energy fitted to special quasirandom structures. Pure Ge and Si diamond references were computed in 1024-atom cells, the same size as the quasirandom structures, so that finite-size errors cancel in the fitted excess. Complete miscibility in the diamond phase leaves the three-component, three-phase equilibrium with one thermodynamic degree of freedom, making the ternary eutectic a monovariant valley rather than an invariant point. This valley was traced by enforcing a common tangent plane between the liquid, pure FCC-Al, and the diamond solid solution with Si mole fraction $y$:
\begin{equation}\mu_{\mathrm{Al}}^{\mathrm{liq}} = G_{\mathrm{FCC}}(T), \qquad\mu_{\mathrm{Ge}}^{\mathrm{liq}} = \mu_{\mathrm{Ge}}^{\mathrm{dia}}(y), \qquad\mu_{\mathrm{Si}}^{\mathrm{liq}} = \mu_{\mathrm{Si}}^{\mathrm{dia}}(y).\label{eq:valley}\end{equation}
Eq.~\eqref{eq:valley} was solved by numerical continuation in $y$, which varies monotonically along the valley starting from the binary eutectics. As in the binary calculations, FCC-Al was treated as a pure terminal solid.

\subsection{Phase-integrity validation}
\label{sec:validation}

To ensure phase stability across each temperature sweep and prevent spurious phase transitions from corrupting the free energy calculations, all simulations were verified post hoc. Structural phase identity was determined using Steinhardt bond-order classification in \textsc{pyscal} 3 \cite{menon_pyscal_2019}, with a fixed 5\,\AA{} cutoff or Voronoi neighbors used as a fallback where the default adaptive-cutoff neighbor search failed. Simulations were accepted only if they maintained structural integrity at both the start and the end of the sweep: liquid runs required a solid-like atomic fraction below 0.05, whereas solid runs required a solid-like fraction of at least 0.70. Because this classification relies solely on atomic coordinates, it provides a potential-independent validation step. The reproducibility of the workflow was also checked: pure aluminum, computed independently in each binary workflow, gives melting points that agree to within 2.1\,$^{\circ}$C for every potential, as reported in Section~S3 of the Supplementary Information.

\begingroup
\subsection{DFT validation}
\label{sec:dftval}

Each potential was compared with DFT on configurations taken from molecular dynamics at the conditions of the free-energy calculations: FCC and liquid Al, diamond and liquid Ge and Si, the Al$_{70}$Ge$_{30}$ and Al$_{85}$Si$_{15}$ liquids, two ternary liquids, and a Ge$_{50}$Si$_{50}$ diamond solid, with three snapshots of 64 to 108 atoms per state. Each snapshot was computed with both PBE and r$^{2}$SCAN in VASP \cite{kresse_efficient_1996,kresse_ultrasoft_1999} using the MatPES dataset settings \cite{kaplan_foundational_2025}, so that the effect of the functional is obtained from DFT alone and the error of each potential is measured against its own reference functional. Because melting is controlled by the energy of the liquid relative to the solid, the comparison focuses on this difference, in which any constant offset between a potential and the DFT setup cancels. The melting points that PBE and r$^{2}$SCAN themselves would give were then estimated by free-energy perturbation from the potentials, using 20 snapshots per phase near the melting point of the potential and including the electronic entropy. The coverage of Al, Ge and Si in each training set is summarized in Section~S7, and the settings, per-state results and perturbation procedure are given in Sections~S8 and S9 of the Supplementary Information.
\endgroup

\section{Results and discussion}

\subsection{Speed benchmarking}

\begin{figure}[t]
    \centering
    \includegraphics[width=0.6\linewidth]{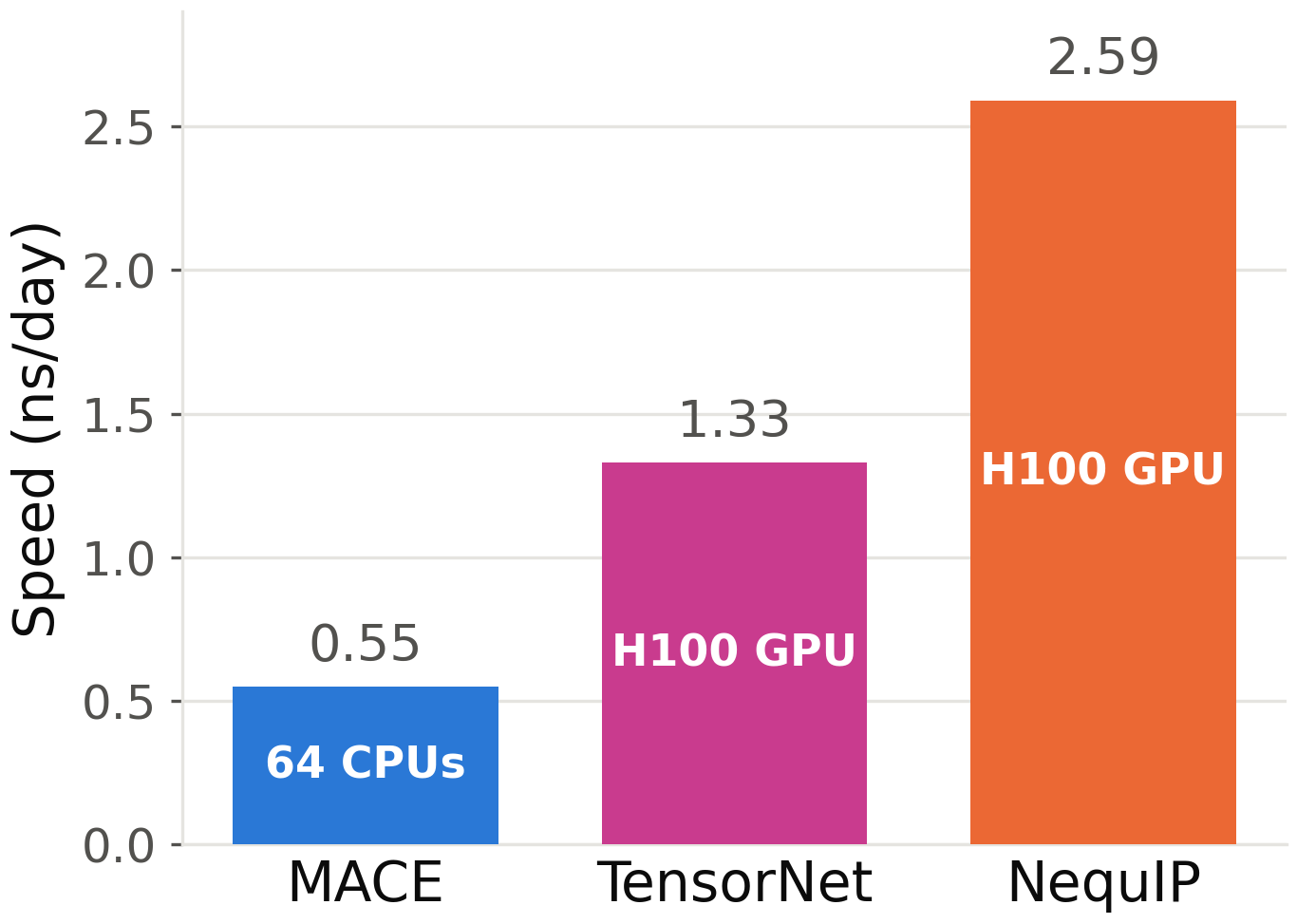}
    \caption{Molecular dynamics throughput on a 4000-atom FCC aluminum cell. MACE runs on 64 CPU
    cores, TensorNet and NequIP on one NVIDIA H100. }
    \label{fig:speed}
\end{figure}

MACE reached 0.55\,ns/day on 64 CPU cores, while TensorNet and NequIP reached 1.33 and 2.59\,ns/day, respectively, on a single H100 GPU (Fig.~\ref{fig:speed}). While the CPU route is slower, it is still useful for research groups with limited GPU resources, and it has been shown to scale well with more CPU resources \cite{batatia_foundation_2025}. Neither TensorNet nor NequIP uses the full memory of a GPU, so several structures can share one card: three for NequIP-OAM-M and two for TensorNet. Each job then runs more slowly than the single-job rates in Fig.~\ref{fig:speed}, because the jobs compete for GPU resources, but the total throughput increases. The workflow runs multiple structures in parallel, on the same GPU or across GPUs. As a result, computing a full phase diagram with a uMLIP costs a few node-days, compared with the weeks to months typically needed to generate DFT data and fit a specialized potential for the same system \cite{menon_electrons_2024}.

\subsection{Binary phase diagrams}
\label{sec:binary}

\begin{figure}[h]
    \centering
    \includegraphics[width=1\linewidth]{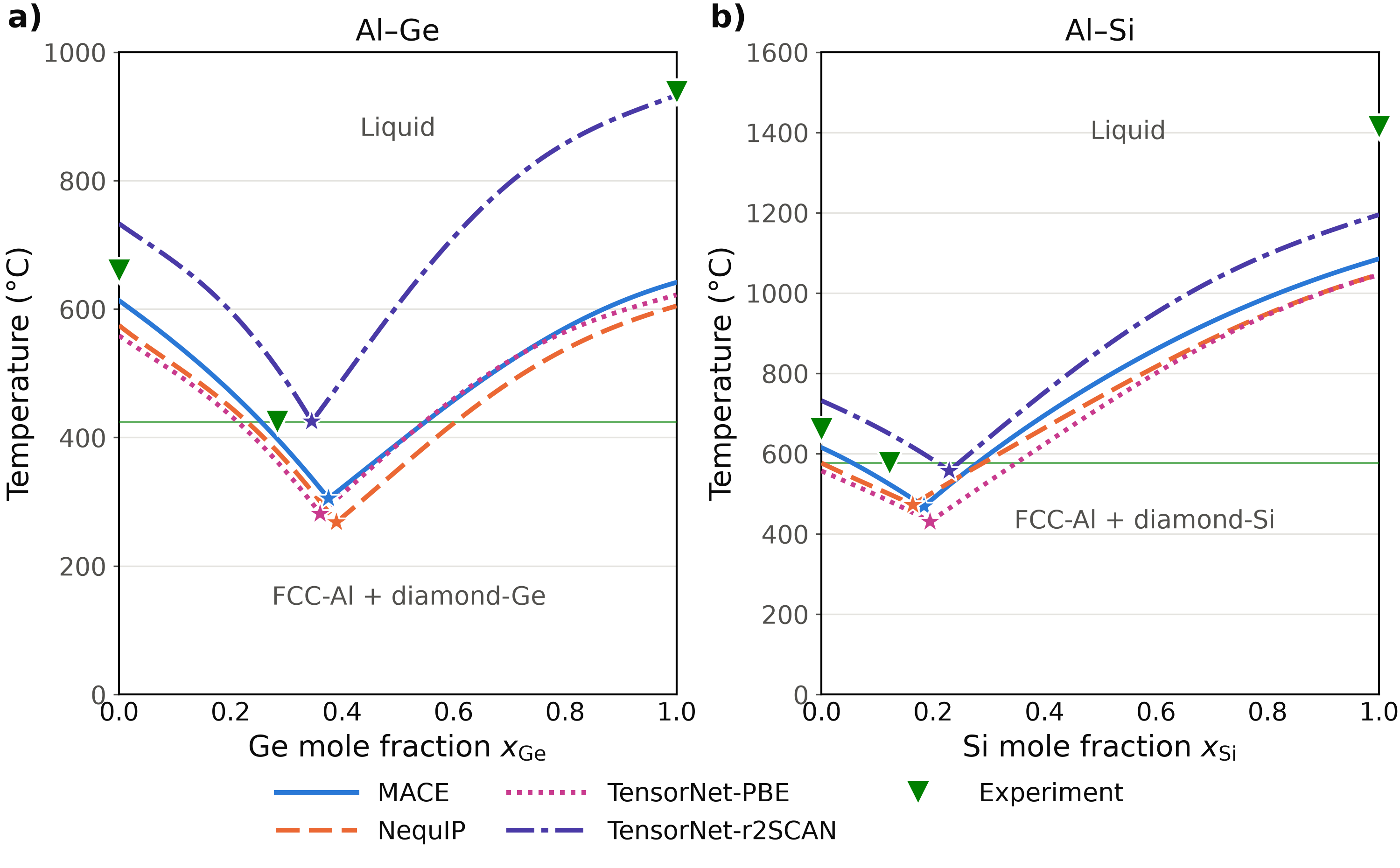}
    \caption{Al--Ge (a) and Al--Si (b) phase diagrams from all four potentials. The eutectic point of each potential is shown as a star; green triangles are the
    experimental melting points and eutectic \cite{mcalister_-ge_1984,murray_-si_1984,perez-quintana_aluminum-germanium_2005}, and the horizontal line is the experimental eutectic isotherm.}
    \label{fig:binary}
\end{figure}

All four potentials return the correct topology for both systems (Fig.~\ref{fig:binary}). In each diagram, two liquidus branches descend from the melting points to a single eutectic, with the expected two-phase fields on either side. The eutectic falls on the aluminum-rich side in Al--Si and nearer mid-composition in Al--Ge. No experimental data enter the calculation, and the position of the eutectic point follows entirely from the absolute Gibbs free energies of the uMLIPs.

For the three PBE-trained models, the aluminum branch lies 46 to 102\,$^{\circ}$C below the experimental melting point in both systems, and their diamond branch lies 296 to 369\,$^{\circ}$C too low at the Ge and Si ends of both diagrams. TensorNet-MatPES-r$^{2}$SCAN behaves differently: it reproduces the Ge melting point to within 5\,$^{\circ}$C, but still underestimates that of Si by 219\,$^{\circ}$C and overestimates that of Al by 72\,$^{\circ}$C (Section~\ref{sec:functional}). The PBE underestimation of the melting point of diamond structures is consistent with the well-documented limitations of the PBE functional in treating strongly directional, covalent bonding due to underbinding errors \cite{huang_cross-functional_2025,wisesa_assessing_2026, dorner_melting_2018}. PBE itself melts Si at 1176\,$^{\circ}$C \cite{dorner_melting_2018} and, from our free-energy perturbation, Ge at about 682\,$^{\circ}$C, about 240 and 255\,$^{\circ}$C below experiment, whereas it melts Al at 615 to 636\,$^{\circ}$C \cite{zhu_performance_2020}, 25 to 45\,$^{\circ}$C below experiment. Most of the Ge and Si error therefore originates in the functional, and the potentials lower the melting points by a further 40 to 130\,$^{\circ}$C for Ge and Si and by up to 80\,$^{\circ}$C for Al (Section~S9 of the Supplementary Information).

\subsection{Interatomic potential against reference DFT functional}
\label{sec:functional}

The two TensorNet potentials have the same architecture, and their training sets were computed on the same pool of structures, the r$^{2}$SCAN set being about 10\% smaller. Comparing them therefore shows mainly the effect of the functional (Fig.~\ref{fig:binary} and Table~S1 of the Supplementary Information). Switching from PBE to r$^{2}$SCAN raises the Ge melting point by 311\,$^{\circ}$C and the Si melting point by 150\,$^{\circ}$C. The three PBE-trained potentials agree with each other to within 37 and 40\,$^{\circ}$C. For Ge and Si, the functional therefore matters more than the potential, consistent with recent elemental benchmarks \cite{huang_cross-functional_2025,wisesa_assessing_2026}.

To separate the two sources of error, we computed the same configurations with the PBE and r$^{2}$SCAN DFT functionals (Section~\ref{sec:dftval}). Replacing PBE by r$^{2}$SCAN changes the liquid--solid energy difference by 26, 134 and 116\,meV/atom for Al, Ge and Si. The PBE-trained potentials reproduce PBE to within 7, 28 and 39\,meV/atom, so for them the functional is the larger source of error. This accuracy does not follow the coverage of high-temperature configurations in the training data (Section~S7 of the Supplementary Information): MACE-MPA-0-medium, trained only on 0\,K relaxations, has the smallest error, whereas NequIP-OAM-M, the only potential trained on high-temperature configurations, is not more accurate. TensorNet-MatPES-r$^{2}$SCAN reproduces r$^{2}$SCAN less well. It places the Ge and Si liquids 60 and 120\,meV/atom too low relative to the solid, an error as large as the difference between the functionals. Its Ge melting point therefore agrees with experiment partly because two errors cancel: r$^{2}$SCAN itself melts Ge at about 1084\,$^{\circ}$C, 146\,$^{\circ}$C too high, and the potential lowers this by about 150\,$^{\circ}$C (Section~S9 of the Supplementary Information). The functional therefore sets the melting points of the covalent elements. A more accurate functional does not, however, by itself give a more accurate potential: the errors of TensorNet-MatPES-r$^{2}$SCAN are as large as the effect of the functional.

\subsection{Eutectic point evaluation}

\begin{figure}[t]
    \centering
    \includegraphics[width=1\linewidth]{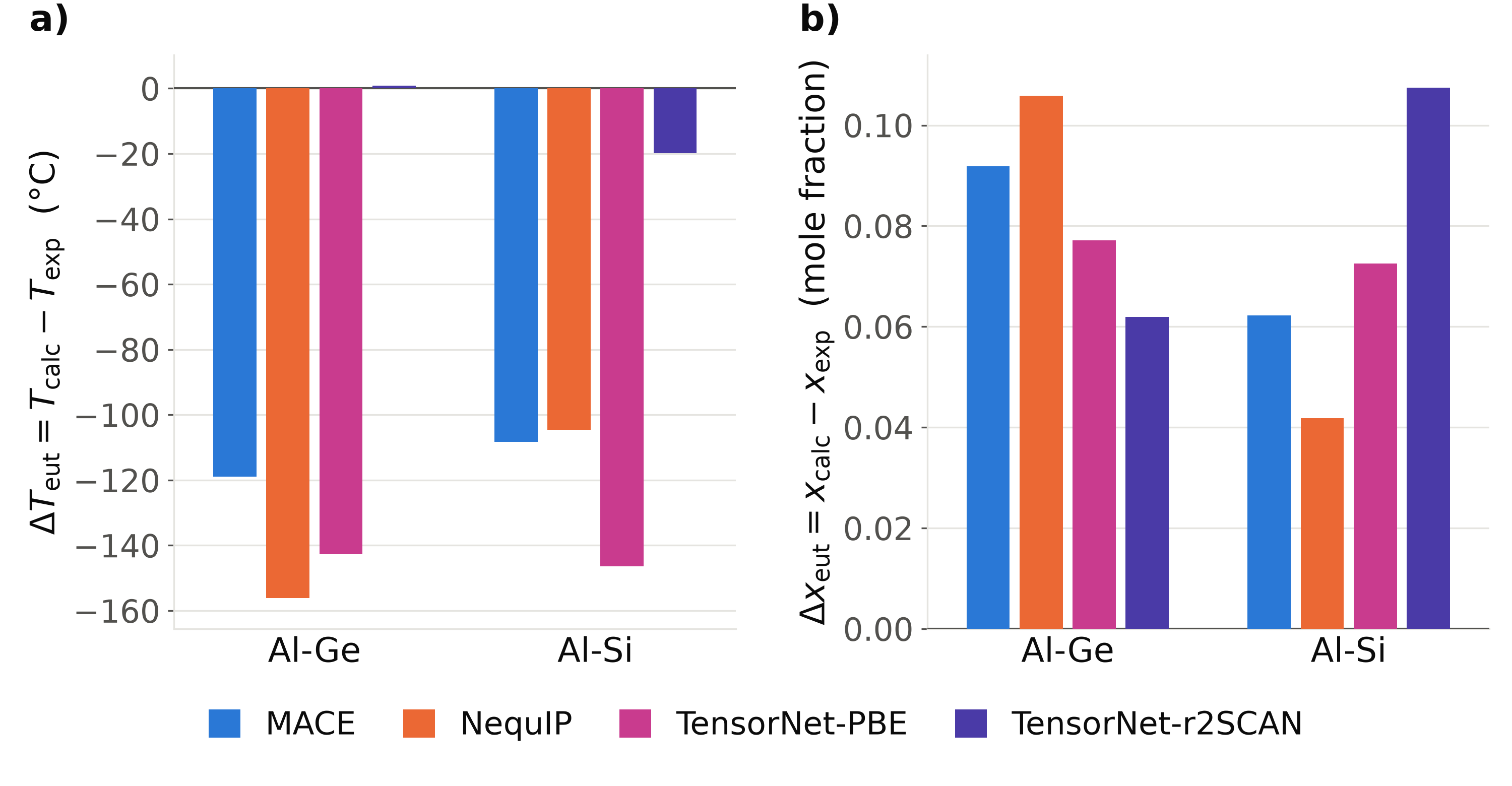}
    \caption{Differences between calculated and experimental eutectic temperature (a) and composition (b). PBE-trained potentials underestimate both eutectic temperatures, and all potentials overestimate the Ge and Si content of the eutectic melt. The fourth bar in each group represents TensorNet-MatPES-r$^{2}$SCAN, which isolates the effect of the DFT functional.}
    \label{fig:eutectic}
\end{figure}

All three PBE-trained potentials place the eutectic temperatures too low (Fig.~\ref{fig:eutectic}(a)): Al--Ge differences range from $-156$ to $-119\,^{\circ}\text{C}$ and Al--Si differences from $-146$ to $-105\,^{\circ}\text{C}$, whereas TensorNet-MatPES-r$^{2}$SCAN is within $1$ and $20\,^{\circ}\text{C}$. Both experimental eutectics are strongly Al-rich ($x_{\mathrm{Al}} \ge 0.70$), so their temperatures follow the Al-rich liquidus and inherit the error in the Al melting point, together with the error in the mixing energy of the liquid (Section~S8 of the Supplementary Information). The close agreement of TensorNet-MatPES-r$^{2}$SCAN is partly due to cancellation of errors. Its Al melting point is 72\,$^{\circ}$C too high, which raises the Al-rich liquidus, while the shift of its eutectic toward the diamond side lowers the eutectic by 71\,$^{\circ}$C for Al--Ge and 92\,$^{\circ}$C for Al--Si, and the two errors nearly cancel.

All potentials shift the eutectic composition toward the diamond side (Fig.~\ref{fig:eutectic}(b)). For Al--Si, predicted compositions exceed the experimental mole fraction ($x_{\mathrm{Si}} = 0.122$ \cite{murray_-si_1984}) by $0.042$ to $0.107$, and for Al--Ge ($x_{\mathrm{Ge}} = 0.284$ \cite{mcalister_-ge_1984}) by $0.062$ to $0.106$. These shifts carry over to the Al--Ge--Si ternary eutectic valley. Overall, these binary calculations show that uMLIP fidelity is strongly property- and system-dependent. TensorNet-MatPES-r$^{2}$SCAN, for example, gives the most accurate Ge melting point, eutectic temperatures and Al--Ge eutectic composition, but the largest error in the Al--Si eutectic composition and a high error in the Al melting point.

\subsection{Transfer to the Al--Ge--Si ternary}
Because germanium and silicon form a continuous (Ge,Si) diamond solid solution, the Al--Ge--Si ternary system retains one thermodynamic degree of freedom at three-phase equilibrium, yielding a monovariant eutectic valley rather than an invariant point. We evaluated the liquid and solid free energies purely from the uMLIPs without incorporating any experimental ternary inputs or assessed parameters, providing a predictive benchmark against experimental measurements \cite{song_solidification_1990}.

\begin{figure}[t]
    \centering
    \includegraphics[width=1\linewidth]{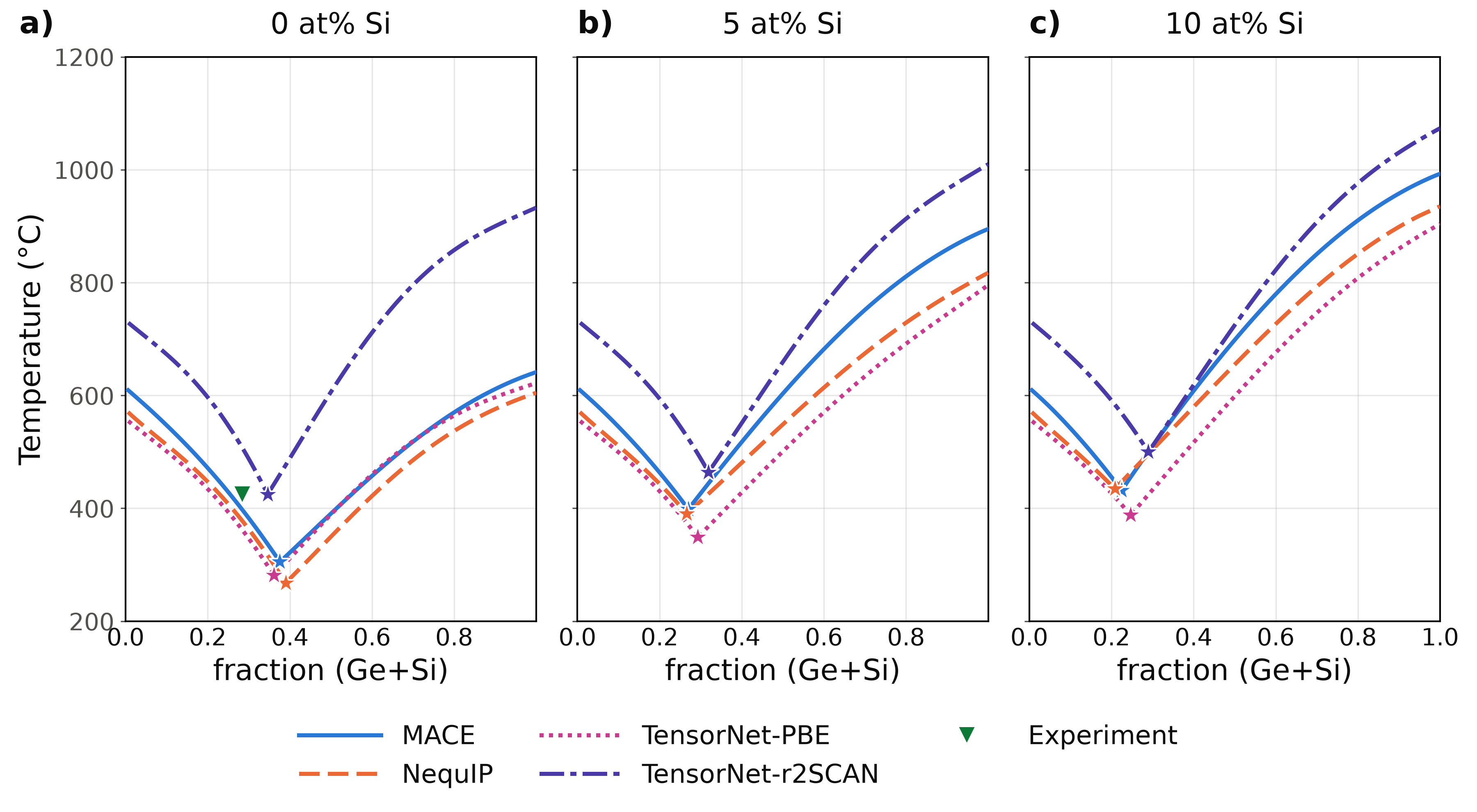}
    \caption{Pseudo-binary sections of Al--Ge--Si at 0 (a), 5 (b), and 10 (c)\,\text{at\%} Si of the overall alloy, calculated directly from each potential's free energies. Each potential is represented by a distinct color and line style, with star markers indicating valley points. The experimental binary Al--Ge eutectic is shown as a green triangle.}
    \label{fig:pseudo}
\end{figure}

All four potentials correctly predict that adding silicon raises the valley temperature and shifts the coexisting liquid toward the Al-rich corner (Fig.~\ref{fig:pseudo}). The temperature rise arises because Si partitions strongly into the diamond solid, which raises its melting point. This partitioning appears both in the calculations and in the measurements of Song and Hellawell \cite{song_solidification_1990}. For example, in TensorNet-MatPES-r$^{2}$SCAN, the predicted valley temperature rises from $425\,^{\circ}\text{C}$ (binary) to $464\,^{\circ}\text{C}$ and $500\,^{\circ}\text{C}$ at $5$ and $10\,\text{at\%}$ Si, compared with $500\,^{\circ}\text{C}$ and $562\,^{\circ}\text{C}$ measured at $5.4$ and $10.6\,\text{at\%}$ Si \cite{song_solidification_1990}.

\begin{figure}[t]
    \centering
    \includegraphics[width=1\linewidth]{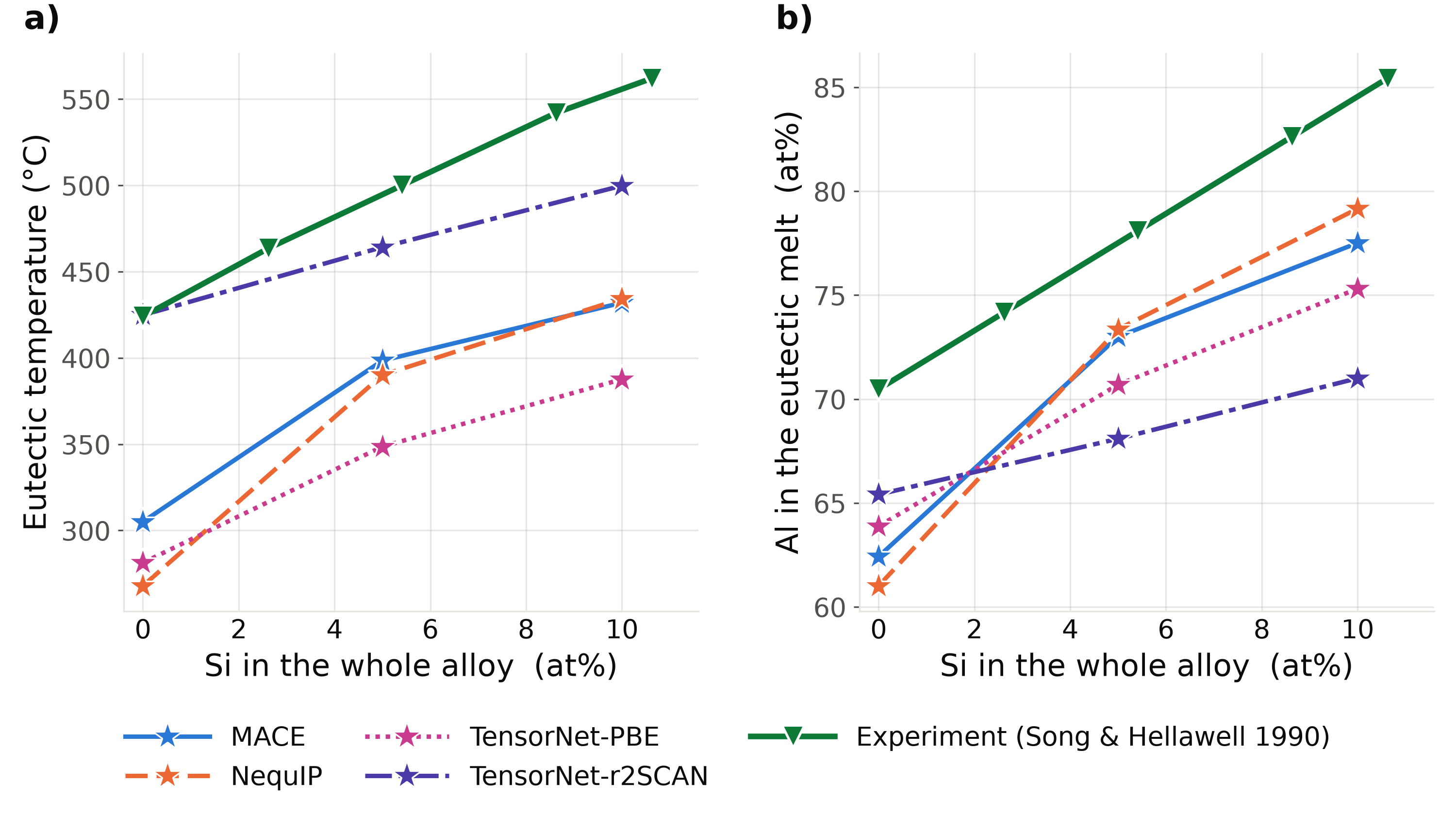}
    \caption{Valley temperature (a) and aluminum content of the eutectic melt (b) along the Al--Ge--Si monovariant valley, compared against the measurements of Song and Hellawell \cite{song_solidification_1990}. Model points are the traced valley evaluated at 0, 5, and 10\,\text{at\%} Si. Along the valley, the overall alloy composition equals that of the eutectic melt, so model and experiment are compared at the same Si content. All potentials recover the trend direction, though there is a large spread in the predictions of the different models.}
    \label{fig:valley}
\end{figure}

The models reproduce the trends observed by Song and Hellawell \cite{song_solidification_1990} (Fig.~\ref{fig:valley}). However, calculated magnitudes vary significantly across potentials. Over the first measured interval (0 to 2.6\,at\% Si), the rise in temperature along the continuously traced valley brackets the experimental slope of $+15.1\,^{\circ}\text{C}/\text{at\%}$ Si, ranging from $+7.2\,^{\circ}\text{C}/\text{at\%}$ Si (TensorNet-MatPES-r$^{2}$SCAN) to $+32.3\,^{\circ}\text{C}/\text{at\%}$ Si (NequIP-OAM-M). Although these slopes do not quantitatively match experiments, these results show that uMLIPs capture the direction of the Si effect on the Al--Ge eutectic point, which is relevant to the processing conditions for MEMS sealing in the presence of Si.

\section{Conclusions}

Four universal machine learning interatomic potentials (uMLIPs) were evaluated by computing the Al--Ge and Al--Si binary phase diagrams alongside the Al--Ge--Si ternary eutectic valley using thermodynamic integration. This workflow required zero system-specific parameterization, offering a turnaround of a few node-days compared to the weeks to months typically needed to generate DFT data and fit bespoke potentials. All four models recover the correct phase topologies, and for Ge and Si their errors depend more on the reference DFT functional than on the architecture and training data. PBE-trained architectures yield tightly consistent predictions that systematically underestimate covalent Ge and Si melting points  by 296 to 369\,$^{\circ}$C, and that of Al by 46 to 102\,$^{\circ}$C, consistent with known PBE functional limitations. Direct DFT calculations attribute most of the Ge and Si error to PBE itself, which melts both elements about 240 to 255\,$^{\circ}$C too low, with the potentials adding a further 40 to 130\,$^{\circ}$C. The size of the potential errors does not follow the amount of high-temperature training data: MACE-MPA-0-medium, trained only on 0\,K relaxations, reproduces PBE most closely. Switching to r$^{2}$SCAN brings the Ge melting point and the binary eutectic temperatures close to experiment and reduces the Si error, albeit at the expense of overestimating the Al melting point. Part of this agreement with the experimental eutectic temperature is due to cancellation of errors.

Because both experimental eutectics are strongly Al-rich, their temperatures follow the Al melting point and the mixing energies of the liquid, and the PBE-trained potentials place them 105 to 156\,$^{\circ}$C too low. All potentials also place the eutectic compositions too far toward the diamond side, by up to 0.11 in mole fraction. Rather than returning a single pass-or-fail verdict, computed phase diagrams evaluate a potential on several distinct thermodynamic quantities.

The Al--Ge--Si ternary calculations showcase direct model transferability without incorporating experimental ternary inputs or assessed parameters. All four potentials reproduce the trends measured by Song and Hellawell \cite{song_solidification_1990}: as Si is added, the valley temperature rises and the coexisting melt becomes richer in Al. While calculated slope magnitudes remain qualitative, these models successfully predict the directional impact of residual Si on elevating bonding temperatures in MEMS eutectic sealing processes.

Three directions follow for uMLIP development. First, training databases require DFT reference functionals that accurately describe metallic and covalent bonding simultaneously without degrading single-element predictions. Second, thermodynamic constructions can be refined by incorporating finite terminal solubilities in FCC-Al and by sampling the liquids closer to the eutectic temperatures, which shortens the range over which their free energies are extrapolated. Third, benchmark evaluations should expand to systems with stoichiometric intermetallic phases to assess uMLIP stability across complex ordered compounds.

Finally, phase diagrams are a demanding benchmark for uMLIPs because they are compared with experiment. The reference functional has its own errors relative to experiment, the potential adds errors in fitting the functional, and these errors do not follow simple measures such as the amount or type of training data. They can add or cancel, by different amounts for each element and each property, so the quality of a computed phase diagram cannot be predicted from static benchmarks, training-set statistics or the reference functional alone. uMLIP fidelity is therefore strongly property- and system-dependent, and each new system of interest requires its own thorough benchmarking.

\newpage
\bibliographystyle{unsrturl}
\bibliography{references}

\end{document}